# Enhancement of Photoluminescence and Low Phytotoxicity of Carbon Dots Synthesized from Industrial Orange By-product and Functionalized with Citric Acid and Ascorbic Acid

Wilfredo Rondan[1], Lucas Lemos[1], M.A.G. Balanta[2], Pedro Holland[1], Hernane Barud[3], and Ana Champi[1]*

[1] Laboratório de Novos Materiais de Carbono: Grafeno, Centro de Ciências Naturais e Humanas, Universidade Federal do ABC (UFABC), Santo André, SP, Brazil.

[2] Universidade Federal de Uberlândia (UFU) – ICENP, Ituiutaba, MG, Brazil.

[3] Laboratório de BioPolímeros e Biomateriais, Universidade de Araraquara (UNIARA), Araraquara, SP, Brazil.

*Corresponding author: ana.champi@ufabc.edu.br

## Abstract

Biomass-derived carbon dots (CDs) are promising nanomaterials for optical, biotechnological, and agricultural applications because of their tunable photoluminescence and potential biological compatibility. In this study, CDs were synthesized from industrial orange by-product through a microwave-assisted route under three conditions: without an additional acid, with ascorbic acid (CDs-AA), and with citric acid (CDs-CA). UV–Vis spectra exhibited characteristic absorption bands near 270 nm and 340 nm, assigned to $\pi$–$\pi^*$ transitions of graphitic domains and $n$–$\pi^*$ transitions associated with surface functional groups, respectively. CDs-AA displayed the highest photoluminescence intensity, indicating more effective surface passivation and enhanced radiative recombination. TEM analysis revealed quasi-spherical nanoparticles with average diameters ranging from 3.08 to 4.14 nm. Raman analysis showed that CDs-AA had the lowest structural disorder $(A_D/A_G = 1.29)$, whereas CDs-CA exhibited the highest ratio $(A_D/A_G = 1.52)$. FTIR analysis confirmed distinct oxygen-containing surface functionalities among the samples. Phytotoxicity was evaluated using *Solanum lycopersicum* seeds exposed to concentrations ranging from 50 to 1000 mg $L^{-1}$. Germination indices ranged from 80.0 to 114.1%, indicating that none of the treatments were phytotoxic. Unmodified CDs and CDs-CA produced stimulatory germination-index responses at selected concentrations, whereas CDs-AA maintained seed germination despite moderate reductions in relative radicle growth. Overall, ascorbic acid-assisted synthesis improved the optical performance of biomass-derived CDs while preserving short-term biological compatibility, supporting their potential use in sensing and sustainable agricultural technologies.

# 1. Introduction

Carbon dots (CDs) are quasi-spherical carbon nanoparticles smaller than 10 nm, comprising a hybridized $sp^2/sp^3$ carbon core surrounded by a surface rich in oxygen- and nitrogen containing functional groups [1–5]. Due to their exceptional optical properties, high biocompatibility, and facile synthesis, CDs have emerged as promising materials for applications in bioimaging, biosensing, light-emitting diodes (LEDs), photocatalysis, and sustainable agriculture [6–9]. In particular, the synthesis of luminescent nanomaterials derived from green and biocompatible sources has become a major challenge due to the typically low luminescence intensity and the difficulty in controlling the parameters that determine both light absorption and emission [10–13].

A critical limitation of most carbon dots is their excitation-dependent photoluminescence, which arises from the heterogeneous distribution of surface emissive states and their associated energy levels [14–16]. This heterogeneity complicates wavelength tuning, reduces emission intensity, and limits reproducibility in practical applications. The surface functional groups responsible for photoluminescence carboxyl (–COOH), hydroxyl (–OH), carbonyl (C=O), enolic (–C(OH)=CH–), and lactone groups strongly influence the electronic transitions ($\pi$-$\pi^*$ and $n$-$\pi^*$) and the nature of the emissive states [17,18]. Consequently, fine control of surface chemistry is crucial to achieve homogeneous emissive states and optimize optical performance.

Biomass-derived precursors, such as citrus residues, fruit peels, leaves, coffee waste, and cellulose, are regarded as ideal candidates for sustainable CD synthesis because of their low cost, low toxicity, and high biocompatibility [19–22]. Orange biomass is particularly attractive because it contains high concentrations of ascorbic acid (vitamin C), a natural reducing agent with multiple hydroxyl groups that can act as both carbon source and surface passivating agent [23]. Recent studies have demonstrated that orange peel-derived CDs can be synthesized via microwave-assisted hydrothermal processes, where cellulose, hemicellulose, and proteins hydrolyze into glucose and amino acids that integrate with soluble compounds such as fructose, ascorbic acid, and phenols to form carbon quantum dots (CQDs) [23]. Notably, CQDs derived from citrus sources have shown promising applications in agriculture, including the alleviation of heavy metal phytotoxicity and the enhancement of plant stress resistance [24].

Citric acid, widely employed in CD synthesis due to its three carboxylic groups and one hydroxyl group, represents an alternative passivation strategy [25]. Citric acid-derived CDs (CA-CDs) typically exhibit strong excitation-dependent behavior due to the polycarboxylic nature of the precursor, which introduces multiple oxidation sites and a broad distribution of surface trap states [25,26]. Comparative studies have shown that the choice of precursor significantly affects the optical properties: while citric acid promotes high surface oxidation, ascorbic acid tends to yield more homogeneous size distributions and more defined emissive states [27].

Despite these advances, a systematic comparison of ascorbic acid and citric acid as passivating agents for biomass-derived CDs remains scarce. Moreover, the relationship between precursor chemistry, surface homogeneity, and excitation-dependent versus excitation-independent emission has not been fully elucidated for orange biomass precursors. Understanding this relationship is essential for designing CDs with tunable and reproducible optical properties for biosensing and agricultural applications.

In this work, carbon dots were synthesized from carbonized orange biomass by a microwave-assisted route under three different conditions: without added acid, with ascorbic acid, and with citric acid. We hypothesize that ascorbic acid, due to its reducing character and structural compatibility with orange biomass components, will promote more homogeneous surface passivation compared to citric acid, yielding CDs with enhanced photoluminescence intensity, lower structural disorder, and more uniform emissive states. The structural, optical, and biological properties of the obtained CDs were systematically investigated by UV–Vis spectroscopy, photoluminescence, TEM, Raman, and FTIR spectroscopy. In addition, the phytotoxicity of the synthesized materials was assessed through tomato (*Solanum lycopersicum*) seed germination and early seedling growth assays to verify their short-term phytocompatibility for sustainable agriculture.

## 2. Materials and methods

### 2.1. Materials and chemicals

Ultrapure water produced by a Milli-Q system was used in all experiments. Ammonium hydroxide ($NH_4OH$), ascorbic acid, and citric acid were purchased from LabSynth.

Industrial orange byproduct was gently donated by JBT-Marel and Biosmart Nano both companies from Araraquara-SP, Brazil. Sample was previously stored under frozen conditions, and it was used as the carbon precursor. The orange by-product was first lyophilized and stored in a sealed container. The lyophilized material was thermally treated at 115 °C for 24 h and ground into a homogeneous powder. Three carbon dot samples were prepared from this precursor by microwave-assisted synthesis: CDs (without added acid), CDs-AA (with ascorbic acid), and CDs-CA (with citric acid). A schematic representation of the synthesis procedure is shown in Figure 1.

## 2.2. Synthesis of carbon dots and functionalization with AA and CA

Two grams of the carbonized orange juice residue and 2 mL of $NH_4OH$ were dispersed in 50 mL of ultrapure water under continuous magnetic stirring. The resulting mixture was subjected to microwave irradiation for 10 min, applying alternating cycles of 30 s of heating and 30 s of cooling. Subsequently, the suspension was centrifuged at 3000 rpm for 30 min. The obtained supernatant was collected and filtered through a 0.22 µm membrane [23,28].

In a separate procedure, 1 g of the carbonized precursor, 3 mL of $NH_4OH$, and 1 g of citric acid were dissolved in 50 mL of ultrapure water. This reaction mixture was heated via microwave according to the procedure. Following the thermal treatment, the sample was centrifuged (3000 rpm, 30 min), and the supernatant was recovered and filtered (0.22 µm membrane) [23,28].

For the third synthesis route, 1 g of the carbonized precursor, 4 mL of $NH_4OH$, and 1 g of ascorbic acid were dispersed in 50 mL of ultrapure water under magnetic stirring. The mixture was then exposed to microwave irradiation according to the procedure. Finally, the sample was centrifuged at 3000 rpm for 35 min, and the supernatant was collected and filtered (0.22 µm membrane).

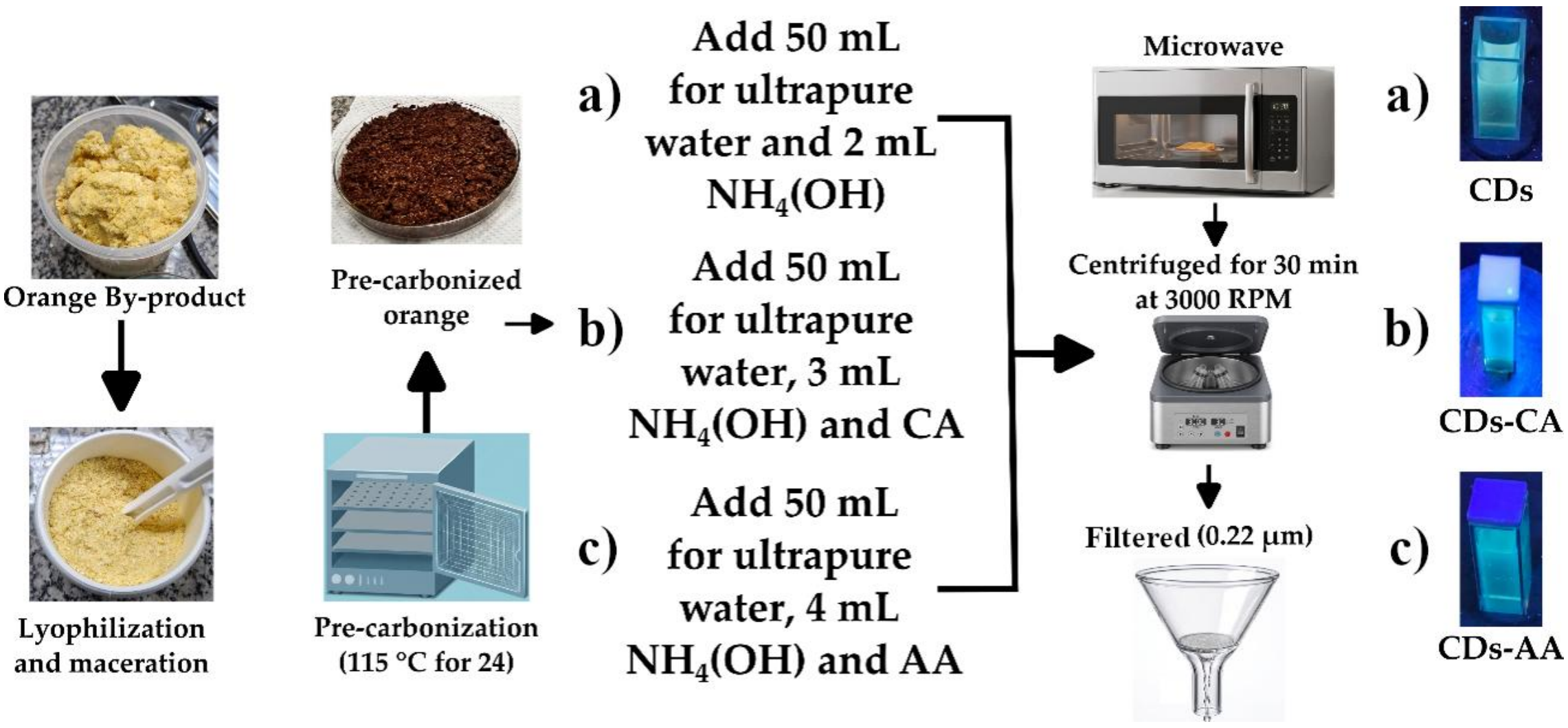

**Figure 1.** Schematic representation of the synthesis and functionalization of carbon dots (CDs). a) Carbon dots are synthesized with ultrapure water and ammonium hydroxide. b) Carbon dots are synthesized with ultrapure water and ammonium hydroxide and modified with citric acid (CA). c) Carbon dots are synthesized with ultrapure water and ammonium hydroxide and modified with ascorbic acid (AA).

### 2.3. Optical characterization of the CDs

UV-vis spectra were recorded in the 190.00 – 600.00 nm range using a Thermo-Scientific Evolution One/One Plus spectrophotometer, operating with a 1 nm bandwidth and a 1.00 nm data interval. PL spectra were recorded with a Varian Cary Eclipse spectrofluorometer.

### 2.4. Morphological and chemical characterization of CDs

Transmission electron microscopy (TEM) was carried out using a Talos F200X G2 microscope (Thermo Fisher Scientific) equipped with a cold field emission gun (FEG-X), a scanning transmission electron microscopy (STEM) module, and high-resolution TEM (HRTEM) capabilities. The morphology, crystalline, particle size, and interplanar spacing of the samples were analyzed using this instrument. Fourier-transform infrared (FTIR) spectra were collected using a PerkinElmer Spectrum 100 spectrophotometer in attenuated total reflectance (ATR), 4 $cm^{-1}$ mode, scanning from 400 to 4000 $cm^{-1}$. Raman spectra were obtained with a WITec Confocal Raman Microscope Alpha300 R, employing a 532 nm green laser with a nominal output power of 45 mW.

## 2.5. Phytotoxicity Assay

The phytotoxicity of the synthesized carbon dots (CDs, CDs-AA, and CDs-CA) was evaluated using a seed germination assay with tomato seeds (*Solanum lycopersicum*). This bioassay provides a sensitive and environmentally relevant method to assess the potential toxic effects of nanomaterials on plant systems. Tomato seeds were surface sterilized by immersion in 2% (v/v) sodium hypochlorite solution for 10 minutes, followed by thorough rinsing with ultrapure water. Thirty seeds were randomly distributed in sterile Petri dishes (90 mm diameter) containing two layers of filter paper moistened with 5 mL of aqueous solutions containing the carbon dots at concentrations of 0 (control, ultrapure water), 50 mg/L, 100 mg/L, 500 mg/L and 1000 mg/L. Each treatment was performed in triplicate ($n = 3$), resulting in a total of 75 seeds per lyophilized CDs samples. (25 seeds × 3 replicates). The Petri dishes (90 mm) were incubated in a growth chamber at $(25 \pm 2)$ °C under a 24 h dark photoperiod with 60% relative humidity for 5 days. Seed germination was monitored daily, and germination percentage was calculated as the ratio of germinated seeds to total seeds. After the 5-day incubation period, root and shoot lengths were measured using a digital caliper. Additionally, the germination (%) was calculated according to the following equation:

$$\text{Germination (\%)} = \frac{\text{(Number of germinated seeds)}}{\text{Total number of seeds sown}} \tag{1}$$

# 3. Results and discussions

## 3.1. Optical characterization of the CDs

Figure 2 shows the UV-Vis absorption spectra along with the photoluminescence (PL) spectra of the three synthesized samples. All spectra exhibit two characteristic bands: a main absorption peak around 270 nm, attributed to $\pi$-$\pi^*$ transitions of C=C bonds in graphitic domains, and a shoulder near 340 nm associated with $n$-$\pi^*$ transitions of oxygen-containing functional groups (Gao et al., 2017; Prasannan and Imae, 2013).

The stronger and sharper absorption band at 270 nm for CDs-AA suggests a more defined $\pi$–$\pi^*$ electronic transition, possibly associated with more uniform $sp^2$ domains. This interpretation is consistent with the narrower particle size distribution observed by TEM (Section 3.2). The lower relative intensity of the n–$\pi^*$ band in CDs-AA suggests a reduced contribution of oxygen-containing surface states compared with CDs and CDs-CA.

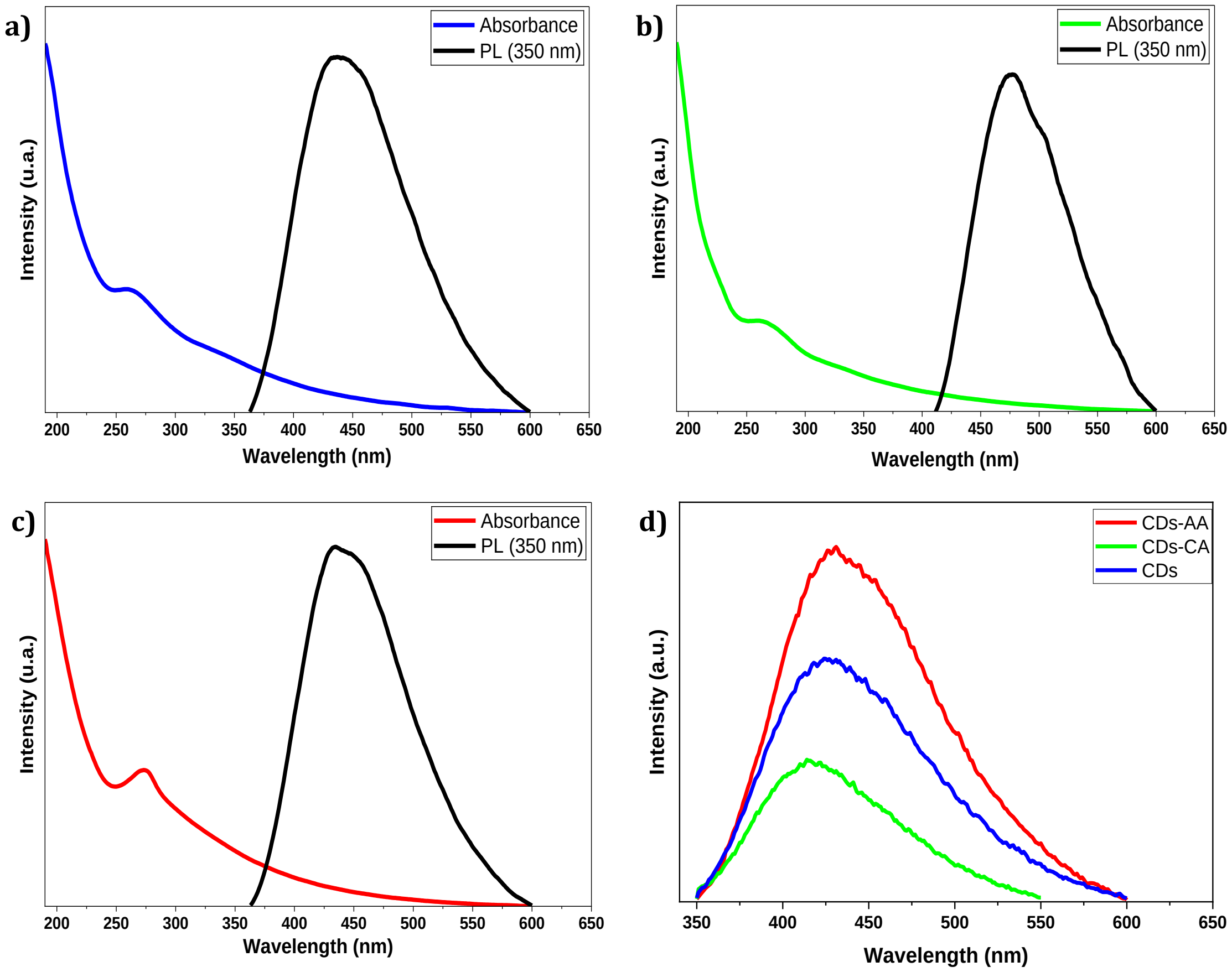

**Figure 2.** a) UV–vis absorption spectra of CDs (blue curve), b) CDs-CA (green curve), and c) CDs-AA (red curve), d) Comparison of the photoluminescence spectra of the three samples under the same excitation wavelength (350 nm).

Figure 2d shows the PL spectra of the three materials (CDs, CDs-AA, and CDs-CA) under the same excitation conditions. It is evident that CDs-AA exhibit the highest PL intensity compared to the other two samples. This enhancement suggests that the synthesis condition employing ascorbic acid produced CDs with higher photoluminescence intensity and lower $A_D/A_G$.

Figure 3 presents the photoluminescence (PL) spectra of the three samples under an excitation wavelength of 350 nm. The samples exhibit a broad emission characteristic of carbon-based nanomaterials, with the CDs-AA sample (Figure 3c) displaying the most intense emission, nearly doubling the intensity of the control CDs (Figure 3a), while CDs-CA showed the lowest PL intensity under the same experimental conditions (Figure 3b). To further investigate the origin of the emission, a Gaussian deconvolution fitting was performed on the PL spectra, revealing two distinct electronic contributions:

- Band 1 (Blue region, ~415–425 nm): Assigned to the $\pi$ - $\pi^*$ transitions from the graphitic core. This contribution is dominant in the CDs-CA sample, representing 72.4% of its total emission area.
- Band 2 (Cyan/Green region, ~474–484 nm): Attributed to surface-state emissions. These states introduce electronic levels sufficient to trap charge carriers, leading to radiative recombination. In the CDs-AA sample, this band is significantly more prominent (43.6%) and exhibits a noticeable red shift to 484.1 nm.

The red shift observed in the CDs-AA sample is consistent with the bandgap reduction associated with the increase in particle size revealed by TEM images and the red shift of the $\pi$ - $\pi^*$ absorption band in the UV–Vis spectra. Furthermore, the enhanced PL intensity in this sample can be attributed to a more homogeneous nanoparticle size distribution and a uniform arrangement of surface functional groups, which promote collective emission at similar energies, resulting in a stronger and more stable luminescence. The PL measurements, shown in Figure 3(b), confirm the red-shifted behavior of the CDs-AA sample. All samples exhibit an absorption maximum around 340 nm, which coincides with the n - $\pi^*$ transitions observed in UV–Vis absorption spectra. Since detection was performed at the luminescence maximum involving contributions from both the core and surface states, the results suggest an efficient charge-transfer coupling between the states associated with n - $\pi^*$ transitions and the energy levels introduced by the surface and graphitic groups. This coupling mechanism may contribute to the enhanced PL intensity observed for the CDs-AA sample.

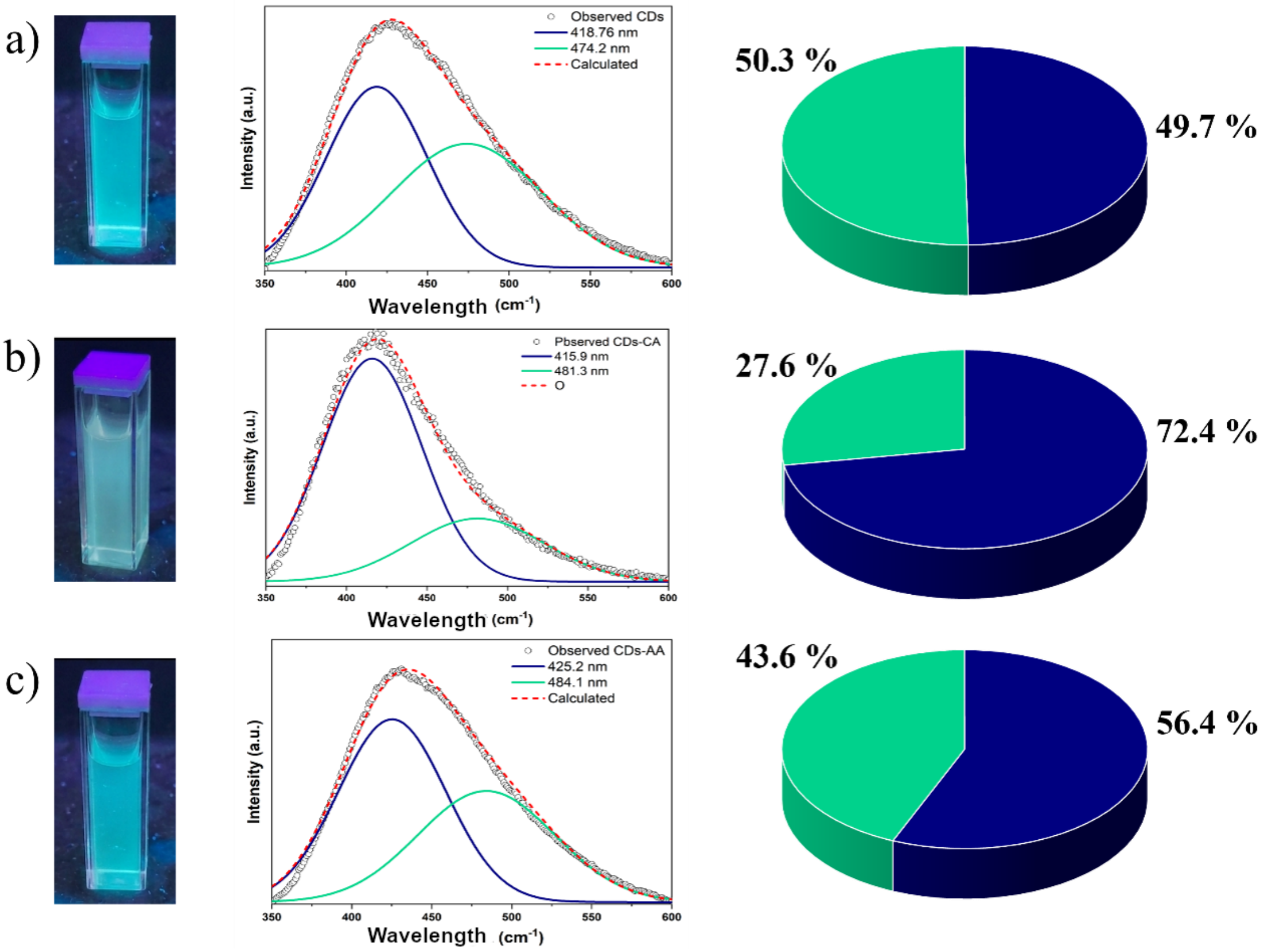

**Figure 3. (a)** Deconvolution of the PL spectra of CDs (black curve), **(b)** CDs-AA (red curve), and **(c)** CDs-CA (gray curve) for the analysis of the two main emission bands.

## 3.2 Morphological and chemical characterization of CDs

Figure 4 shows representative TEM images of the three carbon dot samples. All samples exhibit quasi-spherical morphology with particle sizes within the 1.5–6.5 nm range. The average diameters, determined from the analysis, were (3.46 ± 0.69) nm for CDs, (4.14 ± 0.83) nm for CDs-AA, and (3.08 ± 0.69) nm for CDs-CA. Notably, CDs-AA and CDs present narrower size distributions than CDs-CA, as indicated by their lower standard deviation values. The nearly uniform particle size distribution of CDs-AA suggests that the functional moieties introduced by ascorbic acid were evenly incorporated into the carbon framework, acting as effective surface passivating agents that stabilize nucleation and growth processes.

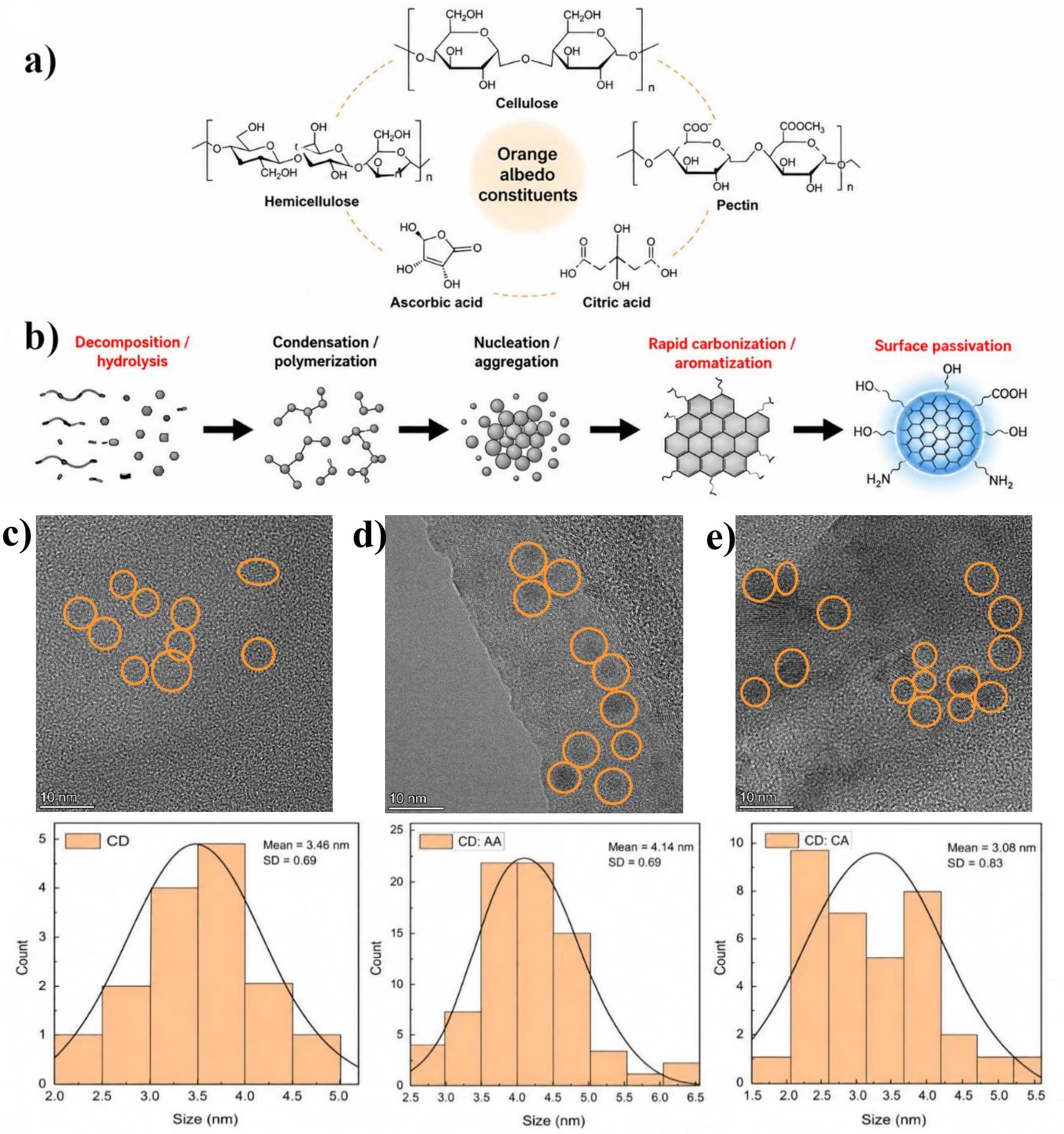

**Figure 4.** a) Representative chemical precursors from orange albedo and added molecules b) Proposed microwave-assisted formation mechanism of carbon dots. TEM images of c) CDs, d) CDs-AA, and e) CDs-CA samples. Selected carbon dots from each sample are highlighted (circled CDs), along with the corresponding particle size distributions.

The FTIR-ATR spectra of CDs, CDs-AA, and CDs-CA are shown in Figure 5. All samples exhibited the main bands commonly observed for carbon dots with oxygen-rich surfaces. A broad band centered at ~3205.5 $cm^{-1}$ was present in all spectra and was assigned to O–H stretching, indicating hydroxyl containing groups and hydrogen-bonded surface species [29,30]. In the intermediate region, the band at ~1570.7 $cm^{-1}$ was attributed mainly to the asymmetric stretching of carboxylate groups ($COO^-$), with possible overlap from conjugated surface vibrations [29]. The band at ~1421.6 $cm^{-1}$ was assigned mainly to the symmetric stretching of carboxylate groups ($COO^-$), with a possible contribution from C–OH vibrations. In the fingerprint region, the band at ~1031.5 $cm^{-1}$ was associated with C–O stretching from alcohol, ether, or other oxygen-containing groups [29,31].

CDs showed the lowest intensity of the oxygen-related bands. CDs-CA exhibited the strongest absorption, especially in the O–H, $COO^-$, and C–O regions. CDs-AA also displayed clear oxygen-containing bands, although the intensity of the C–O band was lower than that of CDs-CA. These results indicate that citric acid and ascorbic acid modified the surface chemistry of the carbon dots in different ways. The stronger apparent O–H, $COO^-$, and C–O bands of CDs-CA suggest a distinct distribution of oxygen-containing functional groups rather than a higher total oxygen-related contribution.

However, the higher photoluminescence of CDs-AA cannot be explained only by a higher amount of C–O groups (Figure 5c and e). The superior emission of CDs-AA is likely linked to the presence of specific functional groups identified during deconvolution. The detection of lactones ~1778 $cm^{-1}$ and esters ~1739$cm^{-1}$ suggests a more rigid surface environment that minimizes non-radiative transitions. Furthermore, the band around ~1538 $cm^{-1}$ may be associated with N–H bending or nitrogen-related surface vibrations, suggesting the possible incorporation of nitrogen-containing surface groups, which is known to enhance photoluminescence by creating efficient radiative recombination centers through $n - \pi^*$ transitions [27,31,32]. This structural optimization, rather than a simple increase in total oxygen content, provides superior surface passivation and explains the nearly two-fold increase in PL intensity compared to the control CDs.

To perform a quantitative analysis of the surface chemistry of the synthesized CDs, the following procedure was applied:

1. **Data Conversion:** Raw transmittance spectra (T%) were converted into absorbance (A) units using the standard relation $A = 2 - \log_{10}(T\%)$ to allow for a linear correlation between peak areas and functional group concentration.

2. **Preprocessing:** A polynomial baseline was subtracted from the converted spectra in the 900 – 4000 $cm^{-1}$ regions to eliminate background noise and scattering effects. The origin was subsequently set to $y = 0$ to ensure positive bands for accurate integration.

3. **Deconvolution:** The processed spectra were fitted to Gaussian peaks using the Fityk software. This allowed for the identification of specific chemical environments, such as nitrogen-related vibrations (N-H bending at ~1538 $cm^{-1}$) and unique carbonyl species exclusive to the CDs-AA sample (~1739 and ~1778 $cm^{-1}$), while the aromatic C=C core was located at ~1580 $cm^{-1}$, $H_2O$ at ~1625 $cm^{-1}$, and C=O at ~1720 $cm^{-1}$.

4. **Quantification:** The degree of surface functionalization was determined by the Oxygen Related Bands (ORB) to total area ratio (ORB: total). This was calculated by subtracting the area of the graphitic C=C peak ($A_{C=C}$) from the total integrated area ($A_{total}$) in the 900 – 4000 $cm^{-1}$ range, as described in Equation (2) and Figure 5b, d and f:

$$ORB: total = \frac{A_{total} - A_{C=C}}{A_{total}} \tag{2}$$

Using this approach, the *ORB:total* ratios were determined to be 97.2% for CDs, 94.8% for CDs-AA, and 94.2% for CDs-CA. The lower *ORB:total* ratio in CDs-AA compared to the control (97.2%) suggests a relative increase in the graphitic C=C core contribution and a more efficient surface passivation. Although CDs-CA shows the lowest total oxygen-related ratio (94.2%), its lower PL intensity indicates that it lacks the specific emissive surface states (such as the lactones and nitrogen-centers found in CDs-AA) required for high-efficiency radiative recombination.

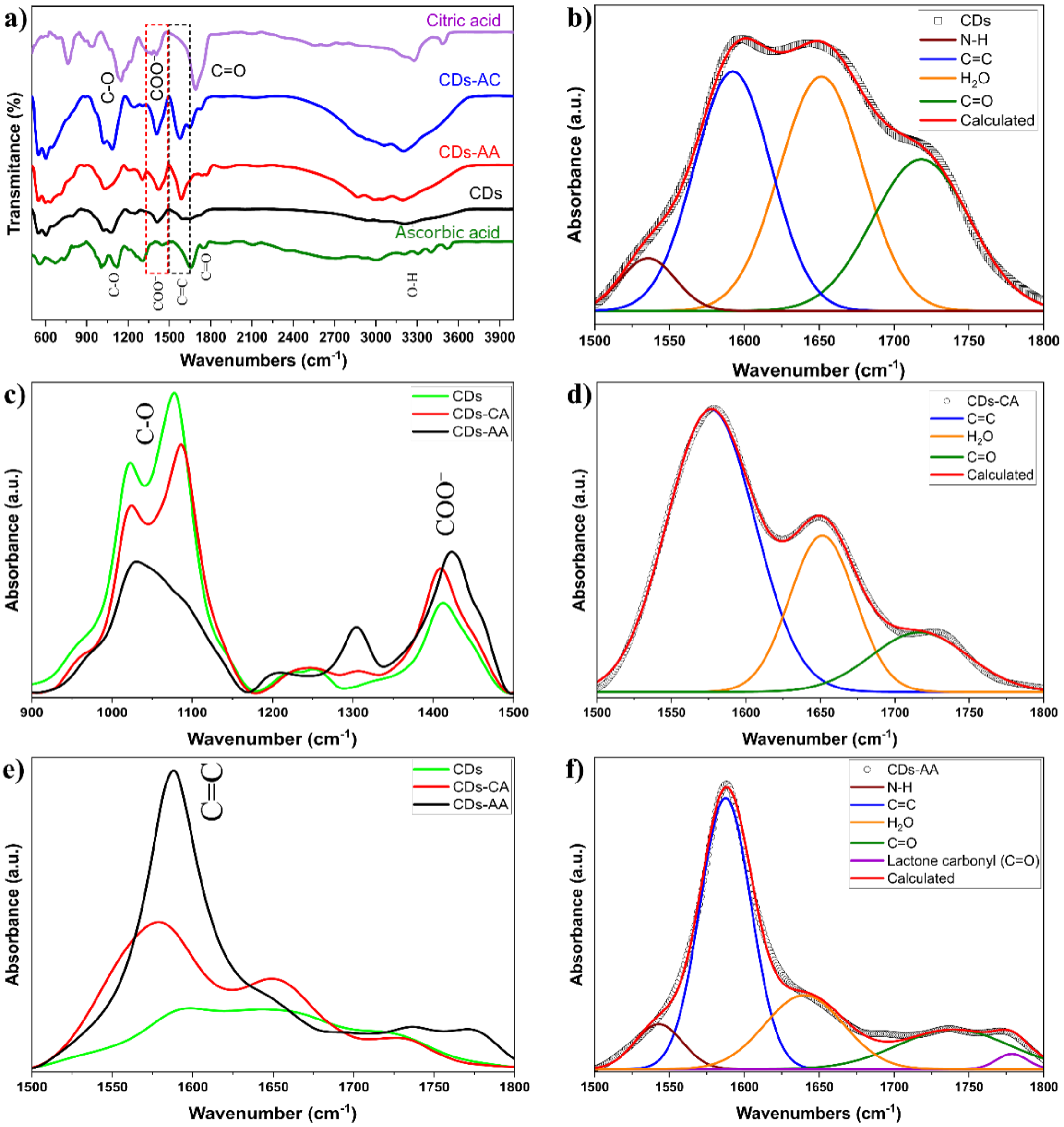

**Figure 5.** a) FTIR spectra of CDs (black curve), CDs-AA (red curve), and CDs-CA (blue curve). c) and e) Normalized FTIR spectra from the CDs. b), d) and f) Deconvolution of the subtracted spectrum to obtain band areas for quantification of ORB.

The Raman spectra of all carbon dot samples exhibited the characteristic D and G bands, together with additional disorder-related features (Figure 6). The G band, located in the 1580–1600 $cm^{-1}$ region, is assigned to the $E_{2g}$ vibrational mode of $sp^2$ hybridized carbon atoms in graphitic or aromatic domains, whereas the D band, observed around 1350–1370 $cm^{-1}$, is a defect-activated mode associated with structural disorder, edge sites, and the disruption of the $sp^2$ carbon network. Additional bands such as D*, D′, and D″ were also identified, indicating the presence of different defect environments and disordered carbon structures [37,38]. In particular, the D′ band is commonly associated with intravalley scattering at defect or edge sites, the D″ band with amorphous or highly disordered carbon contributions, and the D* band with strongly disordered $sp^3$ rich environments [37,38].

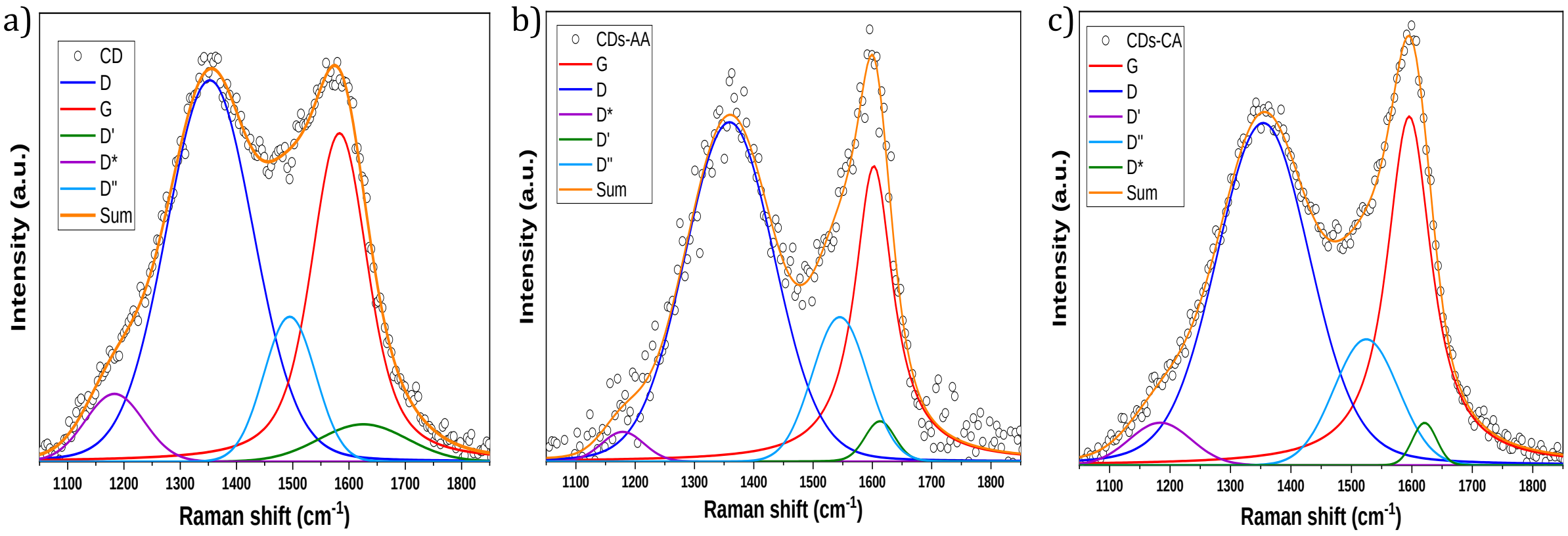

**Figure 6.** Raman spectra of (a) CDs, (b) CDs-AA, and (c) CDs-CA.

**Table 1.** Deconvoluted Raman spectral analysis data.

| Sample | D* ($cm^{-1}$) | G ($cm^{-1}$) | D” ($cm^{-1}$) | D ($cm^{-1}$) | $A_D$ | $A_G$ | $A_D/A_G$ |
| --- | --- | --- | --- | --- | --- | --- | --- |
| CDs | 1183.1 | 1583.1 | 1490.8 | 1353.7 | 0.7 | 0.5 | 1.34 |
| CDs-AA | 1299.5 | 1597.8 | 1517.6 | 1376.8 | 0.3 | 0.3 | 1.29 |
| CDs-CA | 1183.7 | 1595.6 | 1524.5 | 1354.1 | 0.1 | 0.1 | 1.52 |

The degree of structural disorder was assessed through the $A_D/A_G$ ratio obtained from spectral deconvolution [39]. The characteristic Raman shifts and the corresponding $A_D/A_G$ values are summarized in Table 1. The calculated ratios were 1.34 for CDs, 1.52 for CDs-CA, and 1.29 for CDs-AA. These values fall within the range commonly reported for carbon dots and related nanostructured carbons [1,2,4,5], indicating the coexistence of graphitic $sp^2$ domains with defect-containing and partially disordered carbon regions. Among the analyzed samples, CDs-CA exhibited the highest $A_D/A_G$ ratio, suggesting a higher degree of structural disorder, which is consistent with the FTIR results indicating a moderate oxygenated surface. In contrast, CDs-AA showed the lowest $A_D/A_G$ ratio, suggesting comparatively lower disorder and a more preserved carbon framework. This result is consistent with the proposed role of ascorbic acid in promoting a more effective surface passive system during synthesis, which may help limit excessive oxidation and reduce the formation of defect-rich domains. Overall, the Raman results support that the synthesis route influenced the balance between ordered graphitic regions and structurally disordered domains in the obtained carbon dots.

### 3.3. Phytotoxicity Assessment

The phytotoxicity of CDs, CDs-CA, and CDs-AA were evaluated in *S. lycopersicum* seeds at concentrations of 50, 100, 500, and 1000 mg/L (Figure 7). The germination index (GI), which combines relative seed germination (RSG) and relative radicle growth (RRG), ranged from 80.0 to 114.1% for all treatments. According to the adopted classification, GI values between 80 and 100% indicate absence of phytotoxicity, whereas values above 100% indicate an overall stimulatory response (Table 2).

CDs showed GI values between 92.6 and 114.1%, with the highest response at 50 mg/L, where both germination and radicle growth exceeded the control. CDs-CA showed GI values from 82.2 to 106.6%. The values above 100% observed at 100 and 1000 mg/L were mainly associated with increased germination, since radicle growth remained below control. CDs-AA presented GI values from 80.0 to 99.1%, indicating no phytotoxicity, although moderate reductions in radicle growth were observed.

In general, none of the tested carbon-dot formulations induced phytotoxic effects in the concentration range examined. The non-monotonic responses indicate that both the concentration and the surface chemistry were influential in seed germination and radicle development, in agreement with previous reports on carbon-based nanomaterials [13,17].

Table 2. Germination, relative seed germination, relative radicle growth, germination index, and phytotoxicity classification of *Solanum lycopersicum* seeds exposed to carbon dots.

| Treatment | Mean radicle length | Number of germinated seeds | RSG (%) | RRG (%) | GI (%) | Rating |
| --- | --- | --- | --- | --- | --- | --- |
| Control (**T0**) | 113.0 | 19.5 | - | - | - | Control |
| CD 1000 mg/L (**T1**) | 109.5 | 20.5 | 105.1 | 96.9 | 101.9 | Enhances germination and radicle growth |
| CD 500 mg/L (**T2**) | 104.6 | 19.5 | 100.0 | 92.6 | 92.6 | Not phytotoxic |
| CD 100 mg/L (**T3**) | 111.9 | 20.0 | 102.6 | 99.1 | 101.6 | Enhances germination and radicle growth |
| CD 50 mg/L (**T4**) | 119.7 | 21.0 | 107.7 | 106.0 | 114.1 | Enhances germination and radicle growth |
| CD-CA 1000 mg/L (**T5**) | 109.0 | 21.5 | 110.3 | 96.5 | 106.4 | Enhances germination and radicle growth |
| CD-CA 500 mg/L (**T6**) | 95.3 | 19.0 | 97.4 | 84.4 | 82.2 | Not phytotoxic |
| CD-CA 100 mg/L (**T7**) | 94.0 | 25.0 | 128.2 | 83.2 | 106.6 | Enhances germination and radicle growth |
| CD-CA 50 mg/L (**T8**) | 108.2 | 19.5 | 100.0 | 95.8 | 95.8 | Not phytotoxic |
| CD-AA 1000 mg/L (**T9**) | 88.9 | 23.5 | 120.5 | 78.7 | 94.8 | Not phytotoxic |
| CD-AA 500 mg/L (**T10**) | 94.9 | 23.0 | 117.9 | 84.0 | 99.1 | Not phytotoxic |
| CD-AA 100 mg/L (**T11**) | 90.3 | 19.5 | 100.0 | 80.0 | 80.0 | Not phytotoxic |
| CD-AA 50 mg/L (**T12**) | 104.8 | 20.0 | 102.6 | 92.8 | 95.2 | Not phytotoxic |

With RSG (%): relative percentage of seed germination; RRG (%): relative percentage of root growth; GI (%): Germination index

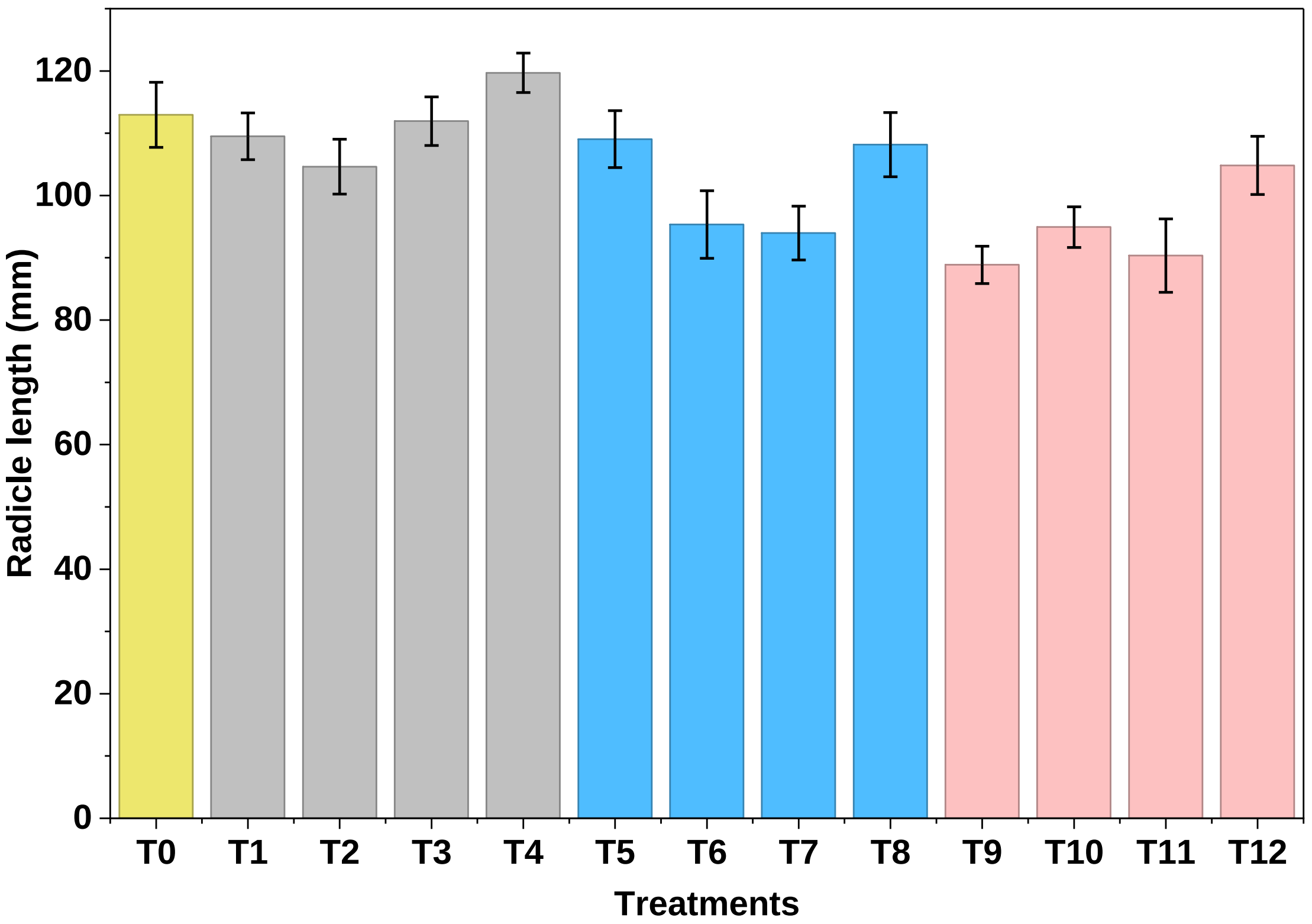

**Figure 7.** Mean radicle length of *S. lycopersicum* seedlings exposed to unmodified carbon dots (CDs), citric acid-functionalized carbon dots (CDs-CA), and ascorbic acid-functionalized carbon dots (CDs-AA) at concentrations of 50, 100, 500, and 1000 mg/L. T0 represents ultrapure-water control.

## 4. Conclusion

Microwave-assisted synthesis produced orange by-product-derived carbon dots with properties dependent on the functionalizing agent. CDs-AA exhibited the highest photoluminescence and the lowest structural disorder $(A_D/A_G = 1.29)$, indicating more effective surface passivation. All samples were non-phytotoxic to *S. lycopersicum* at 50–1000 mg/L, with GI values between 80.0 and 114.1%. Unmodified CDs at 50 mg/L showed the strongest stimulatory response, whereas CDs-AA maintained germination but moderately reduced radicle growth. These results support the optical and biological compatibility of the synthesized CDs, although longer-term plant studies are still required.

## CRediT authorship contribution statement.

A. C.: Conceptualization, Data curation, Formal analysis, Funding acquisition, Investigation, Methodology, Project administration, Resources, Supervision, Validation, Visualization, Writing – review and editing; W. R.: Conceptualization, Investigation, Writing – review and editing; L. L.: Conceptualization, Methodology Investigation; M.A.G. B.: Formal analysis, Writing – original draft, Writing – review and editing; P. H.: Conceptualization, Investigation; H. B.: Investigation. All authors have read and agreed to the published version of the manuscript.

## Declaration of Competing Interest

The authors declare that they have no known financial conflicts of interest or personal relationships that could have given the impression of influencing the work presented in this article.

## Acknowledgments

A. C. thanks for the financial support to “National Council for Scientific and Technological Development – CNPq, Process: 302584/2023-4, 404412/2024-6, FAPESP Grant (2022/11894-1) and the INCT Nanocarbono e Materiais 2D, Process: 408649/2024-0. M.A.G. B. thanks FAPEMIG (Fundação de Amparo à Pesquisa do Estado de Minas Gerais) Grant No. RED-00223-23. W.R.H. thanks for the financial support to “National Council for Scientific and Technological Development – CNPq and INCT Nanocarbono e Materiais 2D, Process: 150275/2026-9 for the scholarship

H. S. B. thanks the State of São Paulo Research Foundation (FAPESP, grants# 2017/50334-3, and 2021/11965-3- CEMASU), the Brazilian National Council for Scientific and Technological Development (CNPq, grant# 302178/2025-2 and 404050/2024-7), INCT Polysaccharides (grant# 406973/2022-9), INCT Circularity in Polymer Materials (grant# 406925/2022-4), and INCT-INFO (National Institute of Photonics, grant# 465763/2014-6). 2024-Current: MCTI/CNPQ Public Call No. 16/2024 - Track 1: Cooperation project. Funding CNPq/MCTI No. 16/2024 (Process: 404050/2024-7).

Finally, the authors thanks CEM at the UFABC for the equipments used for samples characterizations.

## References

[1] O. Dimitriev, D. Kysil, A. Zaderko, O. Isaieva, A. Vasin, Y. Piryatinski, M. Fahlman, A. Nazarov, Photoluminescence quantum yield of carbon dots: emission due to multiple centers versus excitonic emission, Nanoscale Adv. 6 (2024) 2185–2197. https://doi.org/10.1039/D4NA00033A.

[2] K. Sekioka, N. Mosleh, D. Boice, R. Hailstone, X. Sun, Fluorescent carbon dots with dual emissions and solvent-dependent properties for water detection in organic solvents, Mater. Adv. 6 (2025) 2875–2884. https://doi.org/10.1039/D5MA00021A.

[3] H. Shabbir, E. Csapó, M. Wojnicki, Carbon Quantum Dots: The Role of Surface Functional Groups and Proposed Mechanisms for Metal Ion Sensing, Inorganics 11 (2023) 262. https://doi.org/10.3390/inorganics11060262.

[4] A.B. Siddique, S.M. Hossain, A.K. Pramanick, M. Ray, Excitation dependence and independence of photoluminescence in carbon dots and graphene quantum dots: insights into the mechanism of emission, Nanoscale 13 (2021) 16662–16671. https://doi.org/10.1039/D1NR04301C.

[5] P. Zhang, Y. Zheng, L. Ren, S. Li, M. Feng, Q. Zhang, R. Qi, Z. Qin, J. Zhang, L. Jiang, The Enhanced Photoluminescence Properties of Carbon Dots Derived from Glucose: The Effect of Natural Oxidation, Nanomaterials 14 (2024) 970. https://doi.org/10.3390/nano14110970.

[6] A. Kamal, S. Hong, H. Ju, Carbon Quantum Dots: Synthesis, Characteristics, and Quenching as Biocompatible Fluorescent Probes, Biosensors 15 (2025) 99. https://doi.org/10.3390/bios15020099.

[7] R. Lamba, Y. Yukta, J. Mondal, R. Kumar, B. Pani, B. Singh, Carbon Dots: Synthesis, Characterizations, and Recent Advancements in Biomedical, Optoelectronics, Sensing, and Catalysis Applications, ACS Appl. Bio Mater. 7 (2024) 2086–2127. https://doi.org/10.1021/acsabm.4c00004.

[8] D. Saini, A.K. Garg, C. Dalal, S.R. Anand, S.K. Sonkar, A.K. Sonker, G. Westman, Visible-Light-Promoted Photocatalytic Applications of Carbon Dots: A Review, ACS Appl. Nano Mater. 5 (2022) 3087–3109. https://doi.org/10.1021/acsanm.1c04142.

[9] K. Sato, R. Katakami, Y. Iso, T. Isobe, Surface-Modified Carbon Dots with Improved Photoluminescence Quantum Yield for Color Conversion in White-Light-Emitting Diodes, ACS Appl. Nano Mater. 5 (2022) 7664–7669. https://doi.org/10.1021/acsanm.2c01868.

[10] M.A.G. Balanta, W.J.F. da Silva Filho, M.C.G. Souza, R.M.N. de Assunção, A. Champi, R.F. Cuevas, Deconvolution of photoluminescence spectra and electronic transition in carbon dots nanoparticles from microcrystalline cellulose, J. Lumin. 255 (2023) 119607. https://doi.org/10.1016/j.jlumin.2022.119607.

[11] D.K. Kar, P. V, S. Si, H. Panigrahi, S. Mishra, Carbon Dots and Their Polymeric Nanocomposites: Insight into Their Synthesis, Photoluminescence Mechanisms, and Recent Trends in Sensing Applications, ACS Omega 9 (2024) 11050–11080. https://doi.org/10.1021/acsomega.3c07612.

[12] H.A. Nguyen, I. Srivastava, D. Pan, M. Gruebele, Unraveling the Fluorescence Mechanism of Carbon Dots with Sub-Single-Particle Resolution, ACS Nano 14 (2020) 6127–6137. https://doi.org/10.1021/acsnano.0c01924.

[13] Q. Zhang, R. Wang, B. Feng, X. Zhong, K. (Ken) Ostrikov, Photoluminescence mechanism of carbon dots: triggering high-color-purity red fluorescence emission through edge amino protonation, Nat. Commun. 12 (2021) 6856. https://doi.org/10.1038/s41467-021-27071-4.

[14] G.E. LeCroy, F. Messina, A. Sciortino, C.E. Bunker, P. Wang, K.A.S. Fernando, Y.-P. Sun, Characteristic Excitation Wavelength Dependence of Fluorescence Emissions in Carbon “Quantum” Dots, J. Phys. Chem. C 121 (2017) 28180–28186. https://doi.org/10.1021/acs.jpcc.7b10129.

[15] M. Mondal, S. Pramanik, A mechanism for excitation-dependent emission from carbon nanodots, Mater. Lett. X 18 (2023) 100195. https://doi.org/10.1016/j.mlblux.2023.100195.

[16] L. Rao, Q. Zhang, B. Sun, M. Wen, J. Zhang, G. Zhong, T. Fu, X. Niu, Multicolor Luminescent Carbon Dots: Tunable Photoluminescence, Excellent Stability, and Their Application in Light-Emitting Diodes, Nanomaterials 12 (2022) 3132. https://doi.org/10.3390/nano12183132.

[17] L. Qin, Y. Song, Y. Zhang, W. Gao, X. Meng, Y. Bai, K. Geng, P. Niu, Y. Wang, N. Wu, J. Bai, J. Ma, L. Ren, Concentration dependent carbon nanodots: Tunable luminescent color and fluorescence excitation-wavelength dependence, J. Colloid Interface Sci. 679 (2025) 135–143. https://doi.org/10.1016/j.jcis.2024.10.091.

[18] H. Yi, J. Liu, J. Yao, R. Wang, W. Shi, C. Lu, Photoluminescence Mechanism of Carbon Dots: Triggering Multiple Color Emissions through Controlling the Degree of Protonation, Molecules 27 (2022) 6517. https://doi.org/10.3390/molecules27196517.

[19] V. Bressi, J. Belhaj, R. Zribi, R. Khiari, C. Espro, Sustainable Carbon Dots from Cellulose Precursors for Environmental Sensing: Recent Trends and Outlook, Nanomaterials 15 (2025) 1649. https://doi.org/10.3390/nano15211649.

[20] D. Chávez-García, M. Guzman, V. Sanchez, R.D. Cadena-Nava, Green synthesis of biomass-derived carbon quantum dots for photocatalytic degradation of methylene blue, Beilstein J. Nanotechnol. 15 (2024) 755–766. https://doi.org/10.3762/bjnano.15.63.

[21] C. Kang, Y. Huang, H. Yang, X.F. Yan, Z.P. Chen, A Review of Carbon Dots Produced from Biomass Wastes, Nanomaterials 10 (2020) 2316. https://doi.org/10.3390/nano10112316.

[22] W. Matyjasik, K. Matus, O. Długosz, J. Pulit-Prociak, M. Banach, Preparation of Biomass Waste-Derived Carbon Dots by the Thermal Degradation Process, ACS Omega 10 (2025) 22529–22548. https://doi.org/10.1021/acsomega.4c10119.

[23] P.M. Olmos-Moya, S. Velazquez-Martinez, C. Pineda-Arellano, J.R. Rangel-Mendez, L.F. Chazaro-Ruiz, High added value functionalized carbon quantum dots synthetized from orange peels by assisted microwave solvothermal method and their performance as photosensitizer of mesoporous TiO2 photoelectrodes, Carbon 187 (2022) 216–229. https://doi.org/10.1016/j.carbon.2021.11.003.

[24] Y. Jiang, P. Lv, Y. Chen, J. Yuan, V. Arlyapov, N. Zaytsev, K. Wang, Y. Tian, J. Zhang, Biomass-Derived Carbon Dots for Agriculture: Reactive Oxygen Species-Mediated Stress Tolerance, Postharvest Preservation, and Designing for Safety, ACS Mater. Lett. 8 (2026) 1021–1044. https://doi.org/10.1021/acsmaterialslett.5c01683.

[25] L. Vallan, H. Imahori, Citric Acid-Based Carbon Dots and Their Application in Energy Conversion, ACS Appl. Electron. Mater. 4 (2022) 4231–4257. https://doi.org/10.1021/acsaelm.2c01021.

[26] J. Ren, L. Malfatti, P. Innocenzi, Citric Acid Derived Carbon Dots, the Challenge of Understanding the Synthesis-Structure Relationship, C 7 (2021) 2. https://doi.org/10.3390/c7010002.

[27] S. Cailotto, E. Amadio, M. Facchin, M. Selva, E. Pontoglio, F. Rizzolio, P. Riello, G. Toffoli, A. Benedetti, A. Perosa, Carbon Dots from Sugars and Ascorbic Acid: Role of the Precursors on Morphology, Properties, Toxicity, and Drug Uptake, ACS Med. Chem. Lett. 9 (2018) 832–837. https://doi.org/10.1021/acsmedchemlett.8b00240.

[28] A. Prasannan, T. Imae, One-Pot Synthesis of Fluorescent Carbon Dots from Orange Waste Peels, Ind. Eng. Chem. Res. 52 (2013) 15673–15678. https://doi.org/10.1021/ie402421s.

[29] W.G. Gao, X.C. Liu, M.F. Chen, In situ ATR-FTIR investigation and theoretical calculation of the interactions of chromate and citrate on the surface of haematite (α-Fe2O3), RSC Adv. 7 (2017) 41011–41016. https://doi.org/10.1039/C7RA04587E.

[30] I. Golonka, B. Kizior, B.M. Szyja, M.P. Damek, W. Musiał, Assessment of the Influence of the Selected Range of Visible Light Radiation on the Durability of the Gel with Ascorbic Acid and Its Derivative, Int. J. Mol. Sci. 23 (2022) 8759. https://doi.org/10.3390/ijms23158759.

[31] F. Meierhofer, F. Dissinger, F. Weigert, J. Jungclaus, K. Müller-Caspary, S.R. Waldvogel, U. Resch-Genger, T. Voss, Citric Acid Based Carbon Dots with Amine Type Stabilizers: pH-Specific Luminescence and Quantum Yield Characteristics, J. Phys. Chem. C 124 (2020) 8894–8904. https://doi.org/10.1021/acs.jpcc.9b11732.

[32] X.-H. Hu, X. An, Green synthesis of fluorescent carbon dots from ascorbic acid and their application in sensing and biological imaging, Mater. 4 (2024) 100226. https://doi.org/10.1016/j.nxmate.2024.100226.

[33] J. Ren, F. Weber, F. Weigert, Y. Wang, S. Choudhury, J. Xiao, I. Lauermann, U. Resch-Genger, A. Bande, T. Petit, Influence of surface chemistry on optical, chemical and electronic properties of blue luminescent carbon dots, Nanoscale 11 (2019) 2056–2064. https://doi.org/10.1039/C8NR08595A.

[34] M. Egorova, A. Tomskaya, S.A. Smagulova, Optical Properties of Carbon Dots Synthesized by the Hydrothermal Method, Materials 16 (2023) 4018. https://doi.org/10.3390/ma16114018.

[35] M. Lei, Y. Xie, L. Chen, X. Liu, Y. Yang, J. Zheng, Q. Li, Surface state modulation of blue-emitting carbon dots with high quantum yield and high product yield, RSC Adv. 12 (2022) 27431–27441. https://doi.org/10.1039/D2RA05623B.

[36] J.W. Bos, P. de Peinder, J.C.L. Janssens, R. Oord, M. Monai, E.T.C. Vogt, B.M. Weckhuysen, Process Monitoring of Lactone Ring Formation and Opening by Operando Attenuated Total Reflectance Infrared Spectroscopy, Chemistry–Methods 5 (2025) e202500054. https://doi.org/10.1002/cmtd.202500054.

[37] A.Y. Lee, K. Yang, N.D. Anh, C. Park, S.M. Lee, T.G. Lee, M.S. Jeong, Raman study of D* band in graphene oxide and its correlation with reduction, Appl. Surf. Sci. 536 (2021) 147990. https://doi.org/10.1016/j.apsusc.2020.147990.

[38] T.S. Pinheiro, W. Rondan, M.F. Malateaux, M. Lozada, I.Y. Abê, R.M.N. de Assunção, K.F. Albertin, A. Champi, Influence of the Reduction Temperature of TiO2/rGO Nanotubes on the Structural Defects Studied by Raman Spectroscopy, Braz. J. Phys. 55 (2025) 143. https://doi.org/10.1007/s13538-025-01781-2.

[39] C.R. Minitha, R.T. Rajendrakumar, Synthesis and Characterization of Reduced Graphene Oxide, Adv. Mater. Res. 678 (2013) 56–60. https://doi.org/10.4028/www.scientific.net/AMR.678.56.